# UV-induced negative growth of In nanodroplets and mounds from ultrathin In layers on sublimated InP(110)

Songphol Kanjanachuchai [a,*], Thipusa Wongpinij [b], Pat Photongkam [b], Chanan Euaruksakul [b]

[a] *Semiconductor Device Research Laboratory, Department of Electrical Engineering, Faculty of Engineering, Chulalongkorn University, 254 Phayathai Road, Bangkok 10330, Thailand*

[b] *Synchrotron Light Research Institute (Public Organization), Ministry of Higher Education Science Research and Innovation, Nakhon Ratchasima 30000, Thailand*

[*] Corresponding author. *Email address*: songphol.k@chula.ac.th

ABSTRACT:

Ultrathin In layers formed on InP(110) by vacuum sublimation act as reservoirs that, during cooling and simultaneous exposure to ultraviolet (UV) photons, grow into different nanostructures depending on the conductivity type of the underlying semiconductor. In situ observation by synchrotron-based spectroscopic low-energy electron microscopy shows that on *n*-type InP(110), the ultrathin layers grow into two-dimensional (2D) islands or mounds only. On *p*-type InP(110), similar 2D mounds also exist, but they are decorated by nanoscale droplets, indicating a Stranski-Krastanow growth mode. The effects that UV exposure has on the ultrathin In layers are optomechanical in nature as induced quantum electronic stress results in partial decoupling of the layers from the semiconductor surface, driving the released atoms to minimize their energies by forming conductivity type-dependent stable configurations. Semiconductor surfaces with different conductivity types have different workfunctions or, equivalently, different chemical potentials for adatoms which is the physical origin of the observed different morphologies of In on InP. The results provide an experimental proof that the conductivity type of substrates/supports could influence the final morphologies and thus properties of the overgrown metal structures. Consequently, strategies could be devised to ensure flat, ultrathin metallic or even superconducting films of technological and fundamental interests.

# 1. Introduction

Since the discovery of the self-running or self-propelled droplets phenomenon on sublimating GaAs(100) [1], many other III−V semiconducting surfaces and orientations have also been shown [2-6] to exhibit the same type of surface dynamics when subject to ultra-high vacuum (UHV) heating beyond congruent temperature $T_C$ where group-V elements (e.g., As, P) evaporate from the surface at a greater rate than those of group-III (e.g., In, Ga), leaving III-rich surfaces to evolve from ultrathin layers to droplets. Droplets are well understood since they are large and easy to image; It is commonly observed that under sustained heating, droplets grow and ultimately run along orientation-dependent directions as a result of several effects, including chemical potential gradients [1], crystallographic etching [3], and surface reconstruction [7]. On the contrary, ultrathin layers on flat surfaces cannot be observed in real space due to the lack of contrast mechanisms. As a result, little about ultrathin layers is known except that atoms making up these layers are highly mobile, due to the high temperatures (~$T_C$) required to form the ultrathin layers, and that surface tension and the close-packed nature of metallic bonds drive the morphological transformation from layers to droplets. Understanding how ultrathin layers evolve is of fundamental and technological importance since the ultrathin group-III layers themselves could serve as a platform for experimental studies of two-dimensional superconductivity [8], while the resulting droplets could potentially be controlled and modified in subsequent processes to form functional devices either directly, for example as plasmonics structure [9], or indirectly, for example as nucleation centers for nanoholes via droplet etching [10] or for quantum dots (QDs) via droplet epitaxy [11].

Recently, ultrathin In layers on sublimated InP(100) have been in situ observed in real space using spectroscopic low-energy electron microscopy (SPELEEM) where step edges of the ultrathin layers provide spatial contrasts [12]. Through controlled temperature cycling and ultraviolet (UV) exposure, the ultrathin layers can be broken-up and driven toward co-existing, microscopic In droplets on the surface during cooling, or they can be regrown during heating, revealing the coexistence of ultrathin liquid films and microscopic droplets, a delicate state bordering two-dimensional (2D) and three-dimensional (3D) growths.

Stimulated by such finding, this article aims to investigate the presence and evolution of ultrathin In layers on *n*- and *p*-type InP(110). Two important aspects differentiate this from the previous study [12]. First, the focus is on (110)-oriented surface instead of (100). Though ultrathin In layers are present and stable on InP(100), they may not be so on InP(110) since the two orientations have different surface energies [13] and thus wetting and adhesion properties are likely different [14]. In epitaxy, conditions that yield one growth mode on (100) surface may result in a drastically different growth mode on (110) and (111) surfaces [15,16]. Furthermore, (110) is technologically important. Droplets on III−V(110) etch the surface and self propel in perfect parallel solely along the $\langle \overline{1}10 \rangle$ directions [6], making (110) a natural substrate orientation to form planar, self-assembled nanochannels and grooves with potential applications in micro- and nanofluidics.

Second, the behaviors of ultrathin In layers on *n*- and *p*-InP will be compared. Different dopant atoms are known to yield bulk crystals of varying quality due to different lattice incorporation and defects interaction kinetics [17,18]. How discrepancies of *n*- and *p*-type bulk properties affect the growing fronts is not known, but at least for epitaxial QDs the choice of *n*- or *p*-type surfaces does not seem to affect the critical thickness for 3D growth across a wide spectrum of systems and employed substrates [19]. The *n*-versus-*p* comparison is also motivated by integration issues: to be compatible with complementary-type circuitry, active structures, particularly 2D ultrathin layers, must be able to grow on both *n*- and *p*-type surfaces.

Prior to experiments, it was hypothesized that the two surfaces subject to the same treatments should yield similar, if not identical, morphology since the ultrathin In layers should be influenced solely by the InP host, not by the dopant atoms which are outnumbered by orders of magnitude. Experiments, however, proved otherwise, leading to insights that surface conductivity type must be treated as a parameter in crystal growth since, at the ultimate atomic or submonolayer thickness, it can influence the morphology, dimensionality, and thus functionality of overgrowth structures.

# 2. Experimental

*n*- and *p*-type InP(110) wafers were cleaved and mounted onto the sample stage of a low-energy electron microscope (LEEM III, Elmitec). The epiready InP wafers (AXT Inc.) were doped with S to $2.4 \times 10^{18}$ $cm^{-3}$ (*n*-type) or Zn to $3.5 \times 10^{17}$ $cm^{-3}$ (*p*-type). The cleaved samples were radiatively heated from the backside by a direct current $I_F$ passing through a tungsten filament. During heating and cooling, the front side could be observed in situ by multiple techniques including LEEM using low-energy electrons (< 10 eV) from an electron gun, and photoemission electron microscopy (PEEM) using UV. The LEEM microscope is attached to a synchrotron beamline which provides soft X-ray photons, thus allowing X-ray photoelectron spectroscopy (XPS) and microscopy (XPEEM) of the surface [20]. For each surface investigated, the temperature $T$ (i.e. $I_F$ in practice) was ramped up until the oxide desorbed at $T_{deox}$ after which droplets emerged. $T$ was then lowered and the metallic nature of the surface droplets (In) was confirmed either by PEEM where images were formed entirely from photoelectrons, or by combined PEEM-LEEM where images were formed from photoelectrons and low-energy electrons from the electron gun. PEEM images mainly provide metallic-semiconducting contrast whereas LEEM provides sharp topographic contrast. Each surface can be subject to multiple $T$ cycles, with or without UV depending on the purpose. For simplicity and clarity, the progress of the experiments (⇒), the temperature change (↑ for increase, ↓ for decrease), and UV exposure (on or off) will hereafter be described in abbreviated forms. For example, $T\uparrow \Rightarrow T\downarrow_{UV} \Rightarrow T\uparrow_{UV}$ means that $T$ first increases without UV, then decreases under UV, then increases under UV. The key structures and dynamics of interest occurred after the surface had been sufficiently sublimated and left to cool under UV ($T\downarrow_{UV}$). To achieve stable exposure, the 100-W Hg arc lamp (LSB610, LOT Quantum Design GmbH) was kept on throughout the experiments while on/off exposure control was done manually using a mechanical shutter. The temperature was measured using a pyrometer and a thermocouple attached to the sample holder. After sublimation and cooldown, the sample was removed from the LEEM system. Selected samples were further probed by scanning electron microscopy (SEM) and atomic force microscopy (AFM).

# 3. Results and discussion

## 3.1 Overview

All experiments were carried out under UHV conditions by first heating the samples to sublimation, then cooling, with or without UV. *n*- and *p*-InP(110) underwent similar qualitative changes during heating, but differed during cooling under UV.

For heating, it has been established [4] from in situ observations of InP(001), (110) and (111) surfaces that two main changes occur: i) the native oxides thermally desorb at $T_{deox}$ ~ 360 °C, then ii) the exposed InP surfaces evaporate, congruently at first but incongruently beyond $T_C$ ~ 370 °C when liquid In droplets emerge. If at this point the surface temperature $T$ increases much further, droplets will grow in size and number, merge, and the surface will be roughened, even to the naked eye. Such is the fate of early sublimation studies of III−V compounds [21,22]. On the other hand, if heating slows after the first droplets emerge, then a significant portion of the surface will still be flat. The following results were obtained under this latter condition where $I_F$ dwelt close to the point when the first droplets emerged. Typically for InP(110), once In droplets form, the initial circular appearance as shown in the LEEM image in Fig. 1(a) elongates in the $\langle \overline{1}10 \rangle$ direction, becoming rectangular and wire-like, as shown in Fig. 1(b). The density and shape of droplets can be varied from low-density and circular/rectangular to high-density and wire-like, depending on annealing conditions. The surface in Fig. 1(a) is considered soft-annealed whereas the one in Fig. 1(b) is hard-annealed since it is dominated by high density, wire-like droplets. All subsequent results were obtained from soft-annealed surfaces similar to Fig. 1(a), having low-density, circular/rectangular droplets, just before cooling.

On cooling, these micron scale droplets remain fixed in place while the surrounding denuded regions may change under UV excitation. Without UV, the surrounding regions remain featureless. With UV, however, new structures grow around, mostly alongside, the preexisting droplets. The new structures formed during cooling are said to nucleate via UV-induced *negative* growth because UV is required, and growth results from adatoms supplied by sublimation (a subtractive process), not by deposition (an additive process) as in conventional (*positive*) growth. Adatoms in the denuded regions makeup the nonstoichiometric (In-rich) InP surface. Interestingly, the prominent structures grown on *n*- and *p*-InP(110) take different forms. On *n*-InP(110), they appear as mounds as seen in the LEEM image in Fig. 1(c) and the corresponding PEEM image of the same area in Fig. 1(d). On *p*-InP(110), they appear as nanoscale droplets as seen in the LEEM image in Fig. 1(e) and the corresponding PEEM image in Fig. 1(f). The mounds and nanodroplets are located principally along the $\langle \overline{1}10 \rangle$ shoulders of preexisting droplets. The following sections discuss the evolution and characteristics of mounds and nanodroplets on *n*- and *p*-InP(110) separately.

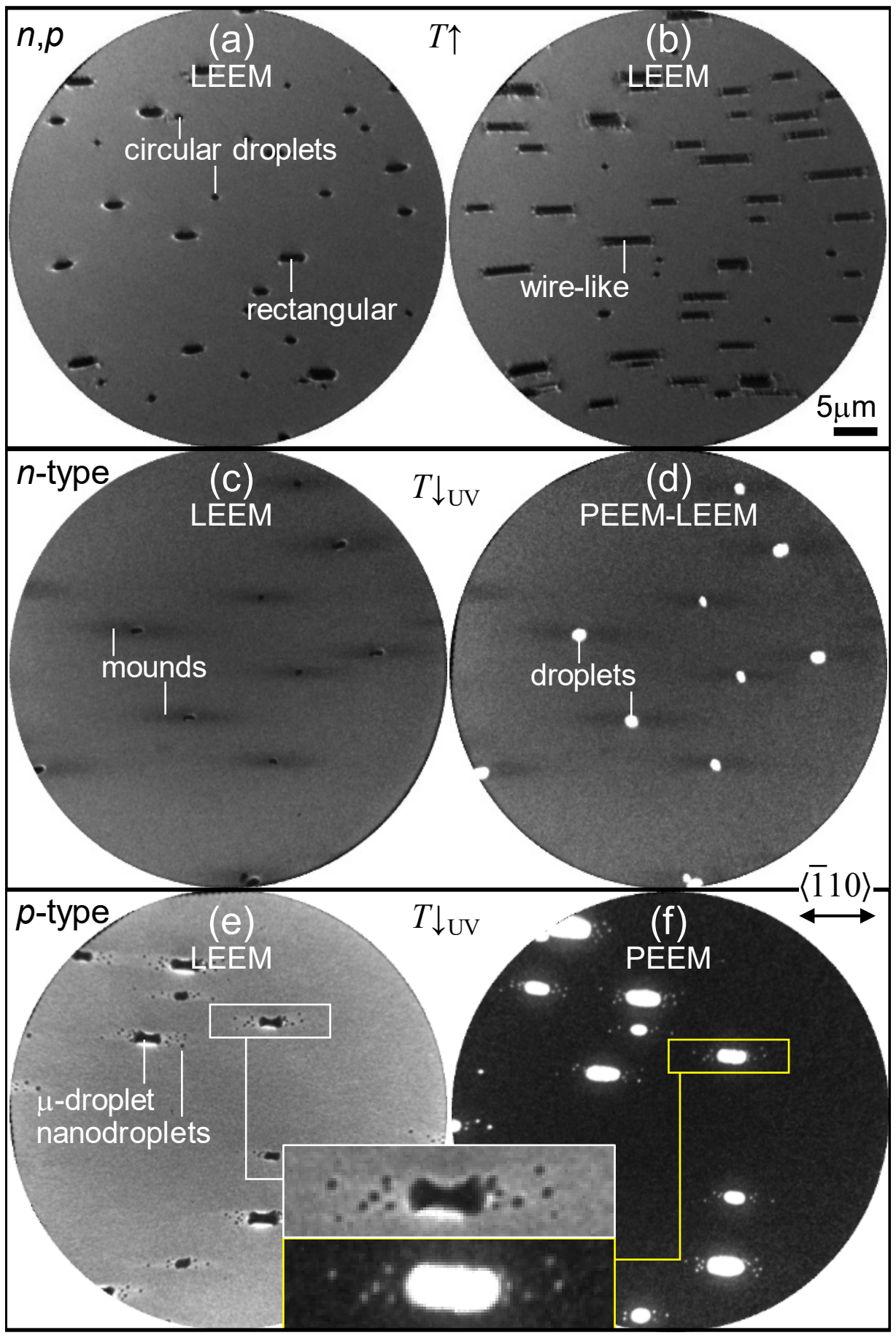

**Figure 1** Morphologies of UHV sublimated InP(110) surfaces. LEEM images of the same area typically observed during heating ($T\uparrow$) of both *n*- and *p*-type InP(110) showing (a) circular and rectangular droplets at 440°C and (b) wire-like droplets at 460°C. For *n*-InP(110) during cooling under UV ($T\downarrow_{UV}$), same-area (c) LEEM and (d) PEEM-LEEM images taken at ~180°C show the presence of mounds along the $\langle \overline{1}10 \rangle$ shoulders of droplets which appear dark (bright) under LEEM (PEEM). For *p*-InP(110) during cooling under UV ($T\downarrow_{UV}$), same-area (e) LEEM and (f) PEEM images taken at ~150°C show the presence of nanoscale droplets along the $\langle \overline{1}10 \rangle$ shoulders of μ-droplets. The insets show that the dark features observed under LEEM are metallic in nature as they appear bright under PEEM. The viewing field is 50 μm in diameter for main images, and 11.7 μm × 3.2 μm for the insets in (e,f). The horizontal axis is in the $\langle \overline{1}10 \rangle$ direction. Imaging electron energy $E$: (a-d) 0.14 eV, (e) 0.69 eV.

## 3.2 *n*-type InP(110): mounds

Surface changes on *n*-InP(110) during one complete temperature cycle ($T\uparrow \Rightarrow T\downarrow_{UV}$), producing microscopic droplets during heating and mounds during cooling, are captured in situ and shown in video V1 (Supporting information). The negative growth of mounds during cooling appears in the latter half of the video from which snapshots are taken and shown in Fig. 2. As $T$ decreases from 316°C in Fig. 2(a) to 272°C in Fig. 2(c), the denuded regions gradually brighten up. As cooling proceeds, the brightness increases, saturates, and the bright areas expand at the expense of the dark areas. Toward the end of cooling at 207°C in Fig. 2(e), the only remaining dark areas are the mounds along the $\langle \bar{1}10 \rangle$ shoulders of the microscopic droplets.

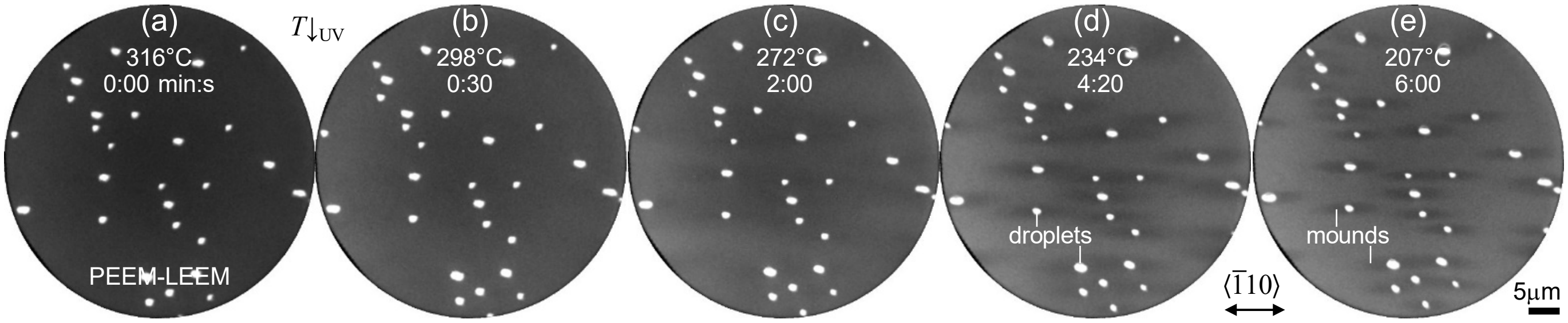

**Figure 2** PEEM-LEEM image series showing the evolution of mounds around In droplets during cooling and simultaneous UV exposure ($T\downarrow_{UV}$) of sublimated *n*-InP(110) surface. As the temperature decreases from (a) 316°C to (b) 298°C, (c) 272°C, (d) 234°C and (e) 207°C, the background brightens while dark mounds form along the shoulders of the droplets in the $\langle \bar{1}10 \rangle$ direction. Imaging conditions: $I_{obj}$ = 1506 mA, $E$ = 0.20 eV. The appearance of bright droplets is due to PEEM, and dark mounds due to LEEM.

The above captures the nucleation of ultrathin In mounds from flat, ultrathin In-rich layers on the nonstoichiometric InP(110) surface. To form such mounds during cooling, UV exposure is necessary. Without UV, mounds do not grow as evident in video V2 (Supporting information) which compares the same surface subject to a temperature cycle without UV ($T\uparrow \Rightarrow T\downarrow$) followed immediately by another temperature cycle with UV ($T\uparrow \Rightarrow T\downarrow_{UV}$). With UV, the ultrathin In layers breakup, exposing the underlying InP surface which has a different workfunction, hence brightness. The breakup of ultrathin In layers under UV was first sighted on sublimated InP(100) and explained in terms of quantum electronic stress (QES) [12,23]: UV photons ejecting photoelectrons from ultrathin In layers, causing the remaining electrons to redistribute among quantized electronic states, inducing in-plane stress or tension sufficient to tip the film-substrate interface over the intrinsic wetting threshold [24]. The effects of QES on thin films are equivalent to those caused by mechanical stress [25]. After the breakup, the released adatoms dewet from the underlying surface and diffuse toward microscopic droplets by virtue of surface tension. Adatoms diffusion is crystallographic in nature [26] and on a similarly prepared InP(100) surface the dark regions around the droplets are isotropic, appearing as halos [12], but on InP(110) here they appear elliptical with principal axis along $\langle \overline{1}10 \rangle$, the fast diffusion direction on (110) surfaces [26].

Before further discussing other habits of mounds, it is important to establish beyond doubt that the dark mounds in Fig. 2(e) are the remaining part of the ultrathin In layers whereas the bright background corresponds to the InP surface. This is shown by the correlation between same-area LEEM images in Figs. 3(a)-(b) and XPEEM in Fig. 3(c). The LEEM image in Fig. 3(a) adopts image settings that most realistically show the rectangular edges of the droplets—the actual shape of droplets ex situ confirmed by SEM, see Fig. S1 (Supporting information). However, this imaging condition is out of focus with the mounds. At a slight change of imaging condition (objective current $I_{obj}$), the edges of the mounds are brought into focus in Fig. 3(b) in the form of black/white boundaries due to LEEM phase contrasts of atomic steps [12,27]. A disadvantage of the imaging condition in Fig. 3(b) is the unrealistic shape of droplets due to defocusing.

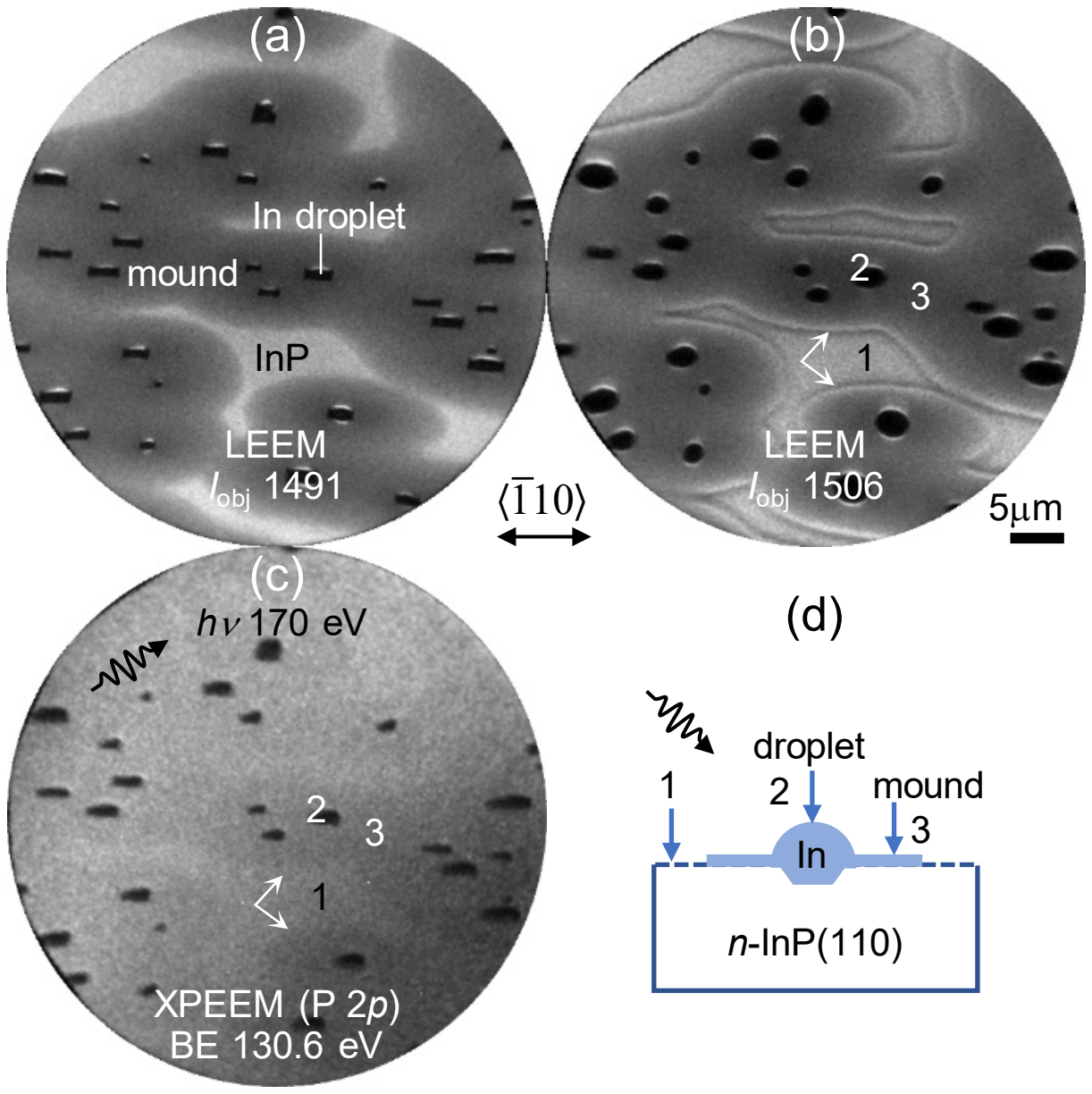

**Figure 3** Same-area (a,b) LEEM ($E = 0.37$ eV) and (c) XPEEM images of *n*-InP(110) surface after UV-induced negative growth of mounds during which the sample temperature was maintained at ~260°C ($I_F = 1.3$ A). LEEM optics (objective current, $I_{obj}$) is adjusted to focus on the edges of (a) the rectangular droplets, $I_{obj} = 1491$ mA, or (b) the mounds, $I_{obj} = 1506$ mA. The XPEEM image in (c), taken at binding energy BE = 130.6 eV for P 2*p*, shows three greyscale levels/labels: (1) corresponds to exposed InP, (2) to droplets, and (3) to mounds, as shown in the schematic cross-section in (d). White arrows in (b,c) show the edges of the mounds.

Chemically, mounds are regions with weaker phosphorus signal than the exposed InP regions as shown in the P 2*p* XPEEM image in Fig. 3(c). The edges of the mounds as seen in XPEEM match those seen in LEEM, see arrows in Figs. 3(b)-(c). Though chemical contrasts (XPEEM) are worse than phase contrasts (LEEM), from the three grayscale levels in Fig. 3(c) it is conclusive that the P 2*p* signals from the InP background (label 1) are the strongest, from the pure In droplets (label 2) are the weakest, and from the mounds (label 3) are intermediate between the two. The P 2*p* signals from the mounds are slightly weaker than those from the exposed InP surface, suggesting that the physical thickness of the mounds must be lower than the photoelectron escape depth (~3 nm [12]) which, together with the black/white phase contrast due to atomic steps, justifies the term “ultrathin”. Since mounds partially block P 2*p* signals, and the only atoms present on the surface in significant amounts are In and P (from survey XPS, see Fig. S2), mounds can only be attributed to In, in the form of ultrathin In layers covering the InP surface as shown in the schematic cross-sectional drawing in Fig. 3(d). It is noteworthy to mention that the LEEM III system is capable of selected-area low-energy electron diffraction ($\mu$LEED) which allows studies of nanoscale films on crystalline substrates [28], but our previous investigation of similar In mounds on InP(100) showed that $\mu$LEED patterns taken with apertures right on the mounds and on areas well away from the mounds do not yield clear differences [12].

The mounds can be considered 2D islands but they are not generally observed, particularly at high temperatures. In standard (positive) growth models [29], deposited layers either grow layer-by-layer as 2D flat films in the Frank-van der Merve (FM) mode if the lattice misfit $\varepsilon$ between the growing layer and the underlying surface is small, or as 3D droplets in the Volmer-Weber (VW) mode if $\varepsilon$ is large. And if $\varepsilon$ is intermediate, growth occurs first in 2D followed by 3D, resulting in a film-plus-island morphology in the Stranski-Krastanow (SK) mode. Growth of metals on semiconductors at high temperatures almost always follow the VW mode [30]. The presence of flat In mounds in negative growth as revealed here on InP(110), and previously on InP(100) [12], support the 2D or FM mode for In on InP. The stability of ultrathin In layers (before breakup) and mounds (after breakup) in negative growth stems partly from the UHV condition since negative growth draws on low vapor pressure material reservoirs on the surface generated from the preceding heating half cycle. In standard growth by deposition, adatoms are supplied from an external source, and for appreciable growth rates the vapor pressure at the surface must be high. The higher pressure and the resulting effects of residual gases possibly play a role in the stark absence of 2D metal islands/mounds on semiconductors, unless growth occurs at very low temperatures, for example, by cryogenically cooling the sample.

In addition to being stable, mounds are controllable and reversible. After they form during cooling under UV, simply by re-heating with UV ($T{\downarrow}_{UV} \Rightarrow T{\uparrow}_{UV}$) or without UV ($T{\downarrow}_{UV} \Rightarrow T{\uparrow}$), they regrow, merge, and blanket the surface as shown in video V3 (Supporting information) and selected LEEM snapshots in Fig. 4.

The starting surface in Fig. 4(a) is the same as those in Fig. 2(e); The appearance differs as a result of imaging mode change from PEEM-LEEM (UV is on) to LEEM (UV is off). The difference is limited to the central droplets only; The dark mounds remain dark indicating that in the combined PEEM-LEEM imaging the dark features of mounds arise principally from LEEM. The droplets appear dark under LEEM, though some have bright spots in the center yielding an overall appearance of a bow-tie or butterfly structure which is typically observed when the imaging condition (the objective lens) is slightly out of focus due to caustic features [31].

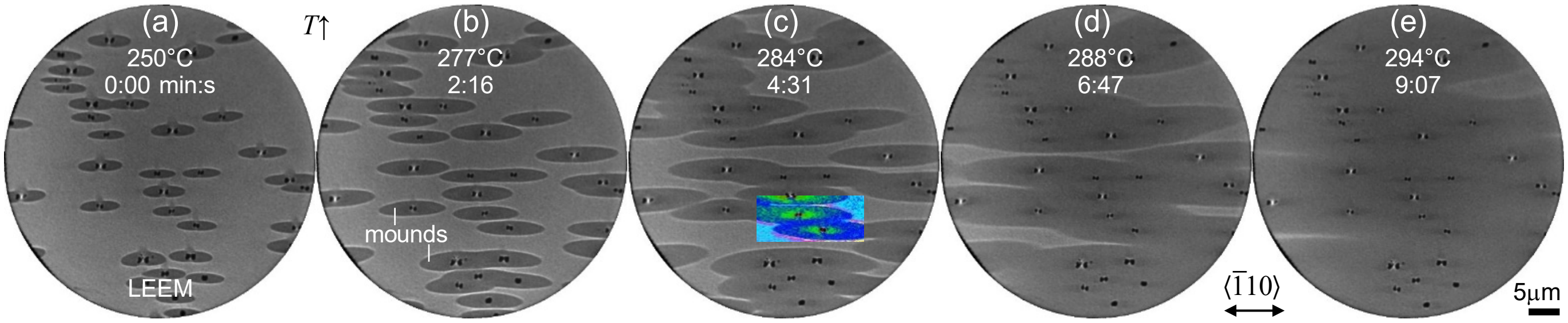

**Figure 4** LEEM image series showing the expansion of mounds during re-heating ($T{\uparrow}$) of the same surface area as in Fig. 2. Since UV is off, the droplets appear dark. As the temperature increases from (a) 250°C to (b) 277°C, (c) 284°C, (d) 288°C and (e) 294°C, the mounds expand and merge to form a contiguous, ultrathin In layer which wets the *n*-InP(110) surface. The rectangular, false-colored area in (c) is superimposed onto the original greyscale image in order to highlight the double shoulders (green-on-blue) feature of the mounds. Imaging conditions: $I_{obj}$ = 1493 mA, $E$ = 0.15 eV.

As $T$ increases from 250°C in Fig. 4(a) to 284°C in Fig. 4(c), the mounds expand. Toward the high temperature end of re-heating in Fig. 4(e), the mounds nearly blanket the entire surface, and the background intensity is nearly uniformly dark, returning the *n*-InP(110) surface to its previous state, i.e. Fig. 2(a), where the surface is covered by ultrathin In layers. Since mounds are atomically thin and at the beginning of re-heating, Fig. 4(a), account for only a small fraction of the surface area, they cannot be the true source providing materials that constitute the regrown ultrathin In layers. Where is the actual source?

The most obvious source is the droplets. Since cooling causes the ultrathin layers to dewet and the released atoms to diffuse toward the droplets, it can be anticipated that during re-heating, material transport reverses. Sinks now become sources, and vice versa. Further scrutiny of Fig. 4 shows that during reheating, the mounds develop a shoulders-on-shoulders feature as highlighted in the false-colored portion of Fig. 4(c). The newly developed shoulder appears darker (green) in the original (false-colored) LEEM image due to thickness-dependent reflectivity. Such intensity profile probably arises as a result of material transport from the droplets toward the InP background via preexisting mounds as shown schematically in Fig. 5(a). The double shoulders feature is not observed during cooling under UV, suggesting that, during dewetting, adatoms are incorporated into droplets without any noticeable effects on the mound thickness as shown schematically in Fig. 5(b). The physical origin of this difference likely results from the hysteretic nature of liquid flow on solid substrates where advancing angle is generally greater than receding angle [14], or the fact that at atomic level diffusing atoms are slightly impeded at the edges of down steps due to the presence of Ehrlich–Schwoebel barrier [13]. Furthermore, the complex competition between quantum confinement and charge transfers between the ultrathin films and the underlying support as described by the electronic growth model cannot be ruled out [32,33].

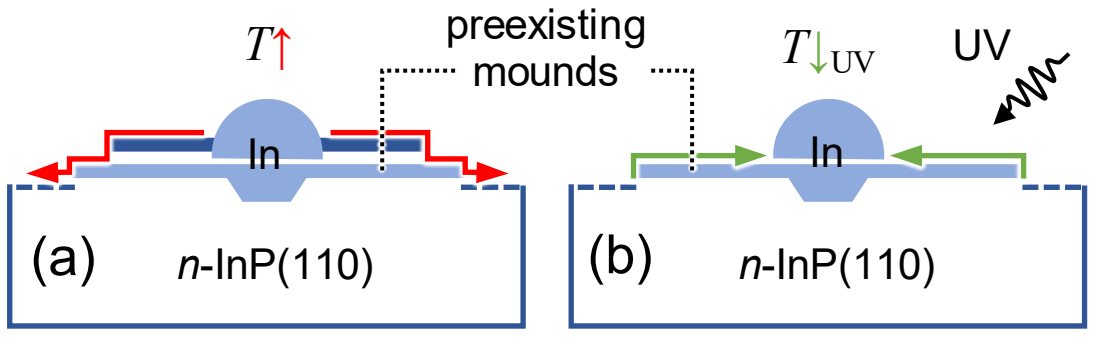

**Figure 5** Schematic cross-section showing material transports on the surface of *n*-InP(110) during (a) re-heating and (b) cooling under UV. The arrows indicate In atoms being transferred (a) from the droplet to the surrounding and (b) vice versa.

Though ultrathin In mounds are stable and controllable on *n*-InP(110) as shown above, they are less so on *p*-InP(110) as will be shown next. In addition, a different and more stable structure emerges when the conductivity type of the surface changes from *n* to *p*.

## 3.3 *p*-type InP(110): nanodroplets

When *p*-InP(110) surfaces are similarly sublimated and left to cool down under UV, the denuded regions do not show obvious signs of breakup when viewed under combined PEEM-LEEM. But when viewed under LEEM only, mounds are confirmed to exist along the $\langle \overline{1}10 \rangle$ shoulders of preexisting droplets similar to the *n*-InP(110) surface above. The mounds on *p*-InP(110) as seen in Fig. 1(e), however, are vague and bright, with some dark spots along their lengths.

Mounds on *p*-InP(110) are attributed to remnants of ultrathin In layers just like those on *n*-InP(110); the reason for the reduced contrast and increased brightness is due to the change in the workfunction $\phi$ of the underlying InP (see the next section). Mounds on *p*-InP(110) are more difficult to observe than those on *n*-InP(110) due not only to poorer contrast but also to lower stability: While mounds on *n*-InP(110) can be sustained at high temperature for chemical probes (XPEEM), mounds on *p*-InP(110) appear only momentarily while the temperature is ramping down, but when the temperature is held still the mounds planarize within seconds to minutes. Despite the difficulties in observation, the physical origin and dynamics of mounds on *p*-InP(110) are qualitatively the same as those on *n*-InP(110) above. The rest of this section focuses on the structures found only on *p*-InP(110).

The small spots on mounds are unique to *p*-InP(110). The spots appear dark in LEEM but bright in PEEM, see the insets in Figs. 1(e)-1(f), confirming that they are metallic In just like preexisting droplets. Their average size (height $h$ ~30 nm and diameter $d$ ~200 nm, see ex-situ AFM image in Fig. S3) is much smaller than those of preexisting droplets ($h$ ~0.6 μm, $d$ ~3 μm), thus they are hereafter referred to as “nanodroplets” whereas the preexisting droplets are referred to as micro- or “μ-droplets”. Two questions immediately come to mind: How are nanodroplets nucleated and why they only form on *p*- but not on *n*-InP(110)?

Chances of capturing nanodroplets right from the beginning are bleak for several reasons. First, the contrast between the ultrathin In layer and the exposed *p*-InP(110) surface is poor, thus it is difficult to set an optimum energy of the probing electrons, i.e. the start voltage (SV). Second, the small size of the nanodroplets makes it difficult to optimize the focusing optics, i.e. the objective lenses setting ($I_{\text{obj}}$). Due to these factors, the nucleation of nanodroplets is studied using PEEM. Even then, valuable information only come from the second temperature cycle onward; for example, from the latter part of the two-cycle process $(T\uparrow \Rightarrow T\downarrow_{\text{UV}})_1 \Rightarrow (T\uparrow_{\text{UV}} \Rightarrow T\downarrow_{\text{UV}})_2$. The first cycle’s cooling half, $(T\downarrow_{\text{UV}})_1$, is when nanodroplets are first nucleated and imaging optics optimized. The first cycle thus merely serves as a sacrificial cycle for the main purpose of optics optimization. The second cycle then dissolves the nanodroplets during the heating half, $(T\uparrow_{\text{UV}})_2$, and re-nucleates them during the cooling half, $(T\downarrow_{\text{UV}})_2$, where nucleation events can be observed in situ.

Starting from the second cycle’s heating half, $(T\uparrow_{\text{UV}})_2$, Fig. 6(a) shows a PEEM image series of the same μ-nanodroplet ensemble from the beginning of heating (a1) to the end (a6) taken from video V4 (Supporting information). As the temperature increases, nanodroplets shrink and disappear one by one until all are gone. The dissolution of nanodroplets is driven by the increased thermal energy and chemical potential gradients. Heating causes the viscosity of In and the surface tension to decrease, spreading materials from the nanodroplets to the surrounding by diffusion, until the surface is covered by ultrathin In layers. Afterward, when the temperature decreases under UV, $(T\downarrow_{UV})_2$, the ultrathin In layers breakup (invisible in PEEM) and nanodroplets re-nucleate as shown in the PEEM image series of the same ensemble in Fig. 6(b), from the beginning of cooling (b1) to the end (b6).

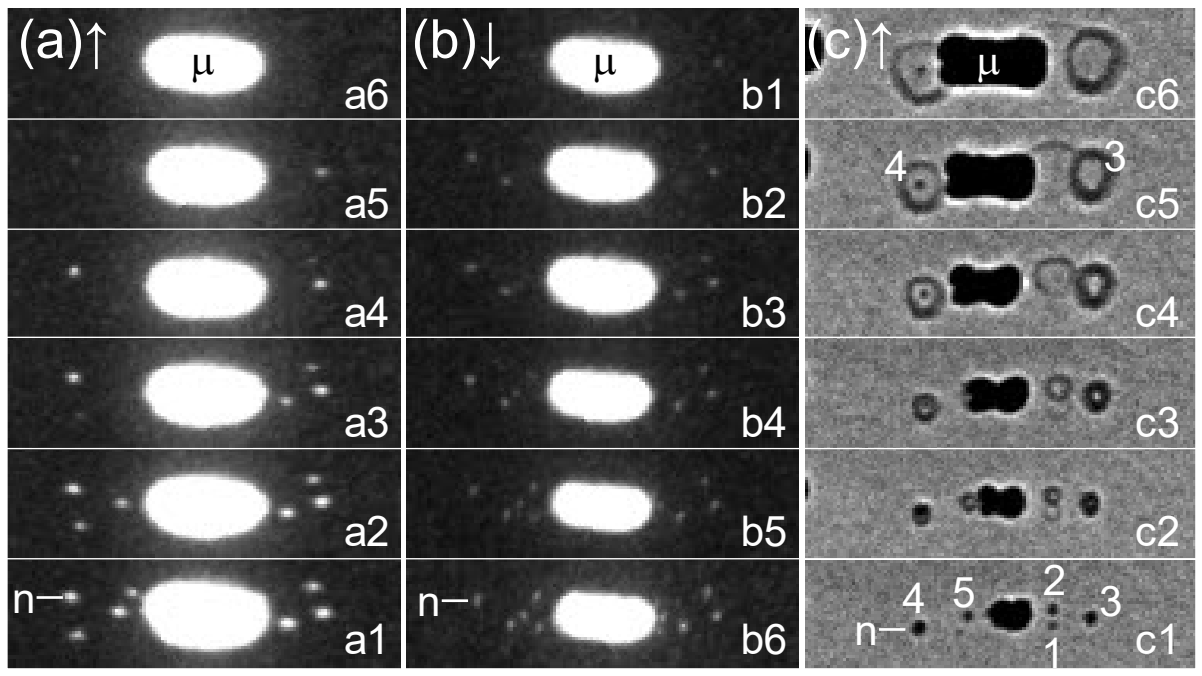

**Figure 6** The dissolution, nucleation, and etching of nanodroplets on *p*-InP(110). Labels μ (n) in the top (bottom) panels represent a typical micron scale droplet (nanodroplet). PEEM image series of the same area showing nanodroplets (a) dissolving during heating from panels a1 to a6 and (b) nucleating during cooling from panels b1 to b6. Imaging conditions were adjusted between (a) and (b) to counter sample drift (change of focus) due to temperature change; the center, micron scale droplets (μ) in (a) and (b) are the same droplet (the same size). (c) LEEM ($E = 0.11$ eV) image series of another area showing that during heating, from panels c1 to c6, the center droplet (μ) expands and become rectangular in shape while the nanodroplets etch the surface; The evolutions of nanodroplets 1 to 5 differ, see main texts for details. Image size: 12.8 μm × 3.6 μm. The horizontal axis is in the $\langle \overline{1}10 \rangle$ direction. Temperature ramps: (a) from 318°C in a1 to 370°C in a6 in 200 s, (b) from 184°C in b1 to 152°C in b6 in 300 s, and (c) from 470°C in c1 to 475°C in c6 in 26 min.

The nucleation of nanodroplets thus observed is partly random, partly deterministic. By comparing the positions of nanodroplets of the two series at low temperatures—Fig. 6(a) a1 versus Fig. 6(b) b6—it can be seen that some nanodroplets nucleate at new positions while some nucleate at the same positions. The latter is likely due to etch pits formation during the dissolution of the first generation nanodroplets. Etch pits have high local energies, making them effective sinks for adatoms, a highly beneficial property toward deterministic positioning of nanostructures [34]. Liquid-droplet etching has been experimentally proven and recently become an important fabrication process used to create nanoholes on III−V surfaces, mostly on GaAs using liquid Ga droplets [10]. The dissolution of liquid In nanodroplets on *p*-InP(110) can likewise be expected to result in etching, following the reaction $In + 2InP \rightarrow 3In + P_2$. This is demonstrated in a separate experimental run. The LEEM image series in Fig. 6(c) shows the evolution of another μ-nanodroplet ensemble during slow heating from the beginning (c1) to the end (c6) when the temperature increased by 5°C in 26 min as a result of thermal lag ($I_F$ = 2.2 A throughout). The μ-droplet expands in the $\langle \overline{1}10 \rangle$ direction while nanodroplets etch the surface. As etching proceeds, etch pits widen approximately isotropically, while nanodroplets can be seen to i) disappear as a result of material transfer to nearby structures and subsequent planarization (see nanodroplet numbers 1-2 in Fig. 6(c)), ii) evolve into flat-bottomed pits (3), iii) evolve into point-bottomed pits (4), or iv) disappear by merging with the μ-droplet (5). The dissolution of nanodroplets could thus result in etch pits (which serve as sinks, memories, for subsequent nucleation) or planarized surface (memoryless). This explains the partially random nature of nanodroplet growth in Fig. 6(b).

On the question of why nanodroplets only form on *p*- but not on *n*-InP(110), a closer look at the interaction between μ- and nanodroplets is needed. The close proximity between the μ- and nanodroplets, and the absence of nanodroplets further along the length of the mounds suggest limited material transfer from μ-droplets. The nucleation of nanodroplets, which only takes place during cooling under UV, most likely results from the net effects of material inflow into the μ-droplet (Fig. 7, arrows 1) and the opposing outflow (arrows 2). The inflow results from the QES-driven breakup of the ultrathin In layers, and the subsequent diffusion of adatoms toward μ-droplets to minimize surface energy. The outflow is generally driven by chemical potential gradients [1]. The relative rates of the two flows dictate the final morphology around the μ-droplet. If the outflow is significant, it can be envisaged that within a few diffusion lengths from the edge of the μ-droplet, some spots on the mounds can accumulate materials from both sources and become thicker than the surroundings. When local thicknesses exceed a certain critical thickness for 3D growth, nanodroplets nucleate and grow. This kind of growth is the same as layer-plus-island or SK mode. On the contrary, if the outflow is insufficient, the inflow will dominate, thus the μ-droplets would grow, the mounds would shrink, and nanodroplets would not form. This qualitative description suggests that the outflow from the μ-droplets on *p*-InP(110) is greater than those on *n*-InP(110). Since transport of group-III atoms on sublimated III−V surfaces is driven in part by chemical potential gradient [1], it is highly likely that the chemical potential of the electrons, i.e. the Fermi energy $E_F$ and, by extension, the workfunction $\phi$, plays a critical role.

This and the previous sections thus provide experimental proofs that the morphology resulting from UV-induced negative growth depends on the conductivity type of the underlying InP(110) surface. However, at high temperatures, particularly ~$T_C$, all substrates are practically intrinsic [35], so substrate types should not yield different results. This, indeed, is the case during heating to form μ-droplets, but not the UV-induced negative growth during cooling which occurs at a relatively low temperature, slightly higher than In melting point and much lower than $T_C$. But how much doping type/concentration plays a role during UV-induced cooling is not obvious, particularly because the surface has been sublimated during previous heating to produce the μ-droplets, and in so doing the effective concentration of dopant atoms at the surface must have changed.

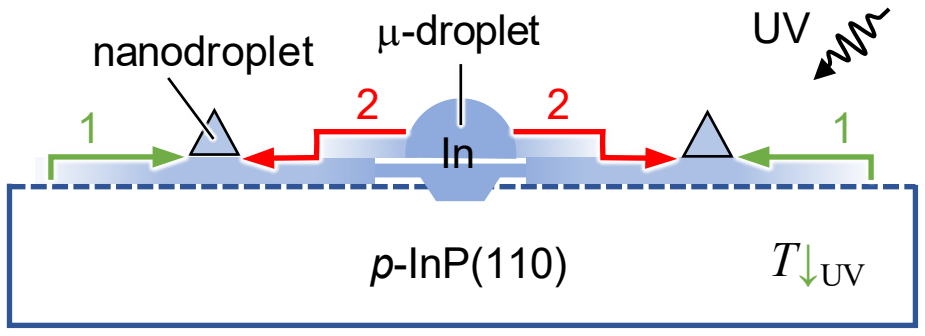

**Figure 7** Schematic cross-section showing material transports on the surface of *p*-InP(110) during cooling under UV: (arrows 1) inflow toward the μ-droplet and (arrows 2) outflow from the μ-droplet. Some spots on the mounds can accumulate sufficient amount of materials for nanodroplets to nucleate and grow.

## 3.4 Sublimated *n*- vs. *p*-InP(110): $\Delta\phi$

This section aims to investigate the workfunction $\phi$ of the *n*- and *p*-InP(110) surfaces after the μ-droplets have formed in order to gauge the surface condition during UV-induced negative growth. Immediately after the nucleation of μ-droplets, the chemical landscape of the surface is quite homogeneous since metallic In atoms dominate the uppermost layers throughout as shown in the schematic cross-section of the initial stage of Fig. 8(a). This makes it difficult to access and measure $\phi$ of the underlying InP, which necessitates the removal of the uppermost In layers by a few additional steps. For example, samples can be transferred to another chamber for thermal oxidation, forming $In_2O_3$ on the surface of In μ-droplets, and $InPO_4$ on the surface of InP(110) as shown in the intermediate stage of Fig. 8(a). Samples can then be returned to the main LEEM chamber where newly formed oxides are partially desorbed, partly revealing the InP surface while preserving some of the oxides as shown in the final stage of Fig. 8(a).

In practice, the oxidation process was carried out by transferring the sample from the main chamber to a connecting chamber with a background pressure of $10^{-9}$ mbar. Then, ultra high purity $O_2$ gas was leaked into the chamber, and the sample was heated up to ~120 °C. The $O_2$ partial pressure during oxidation was $4 \times 10^{-4}$ mbar, and the oxidation time was 30 min. After oxidation, the sample was returned to the main chamber, and the presence of surface oxides was confirmed by XPS (see Fig. S2).

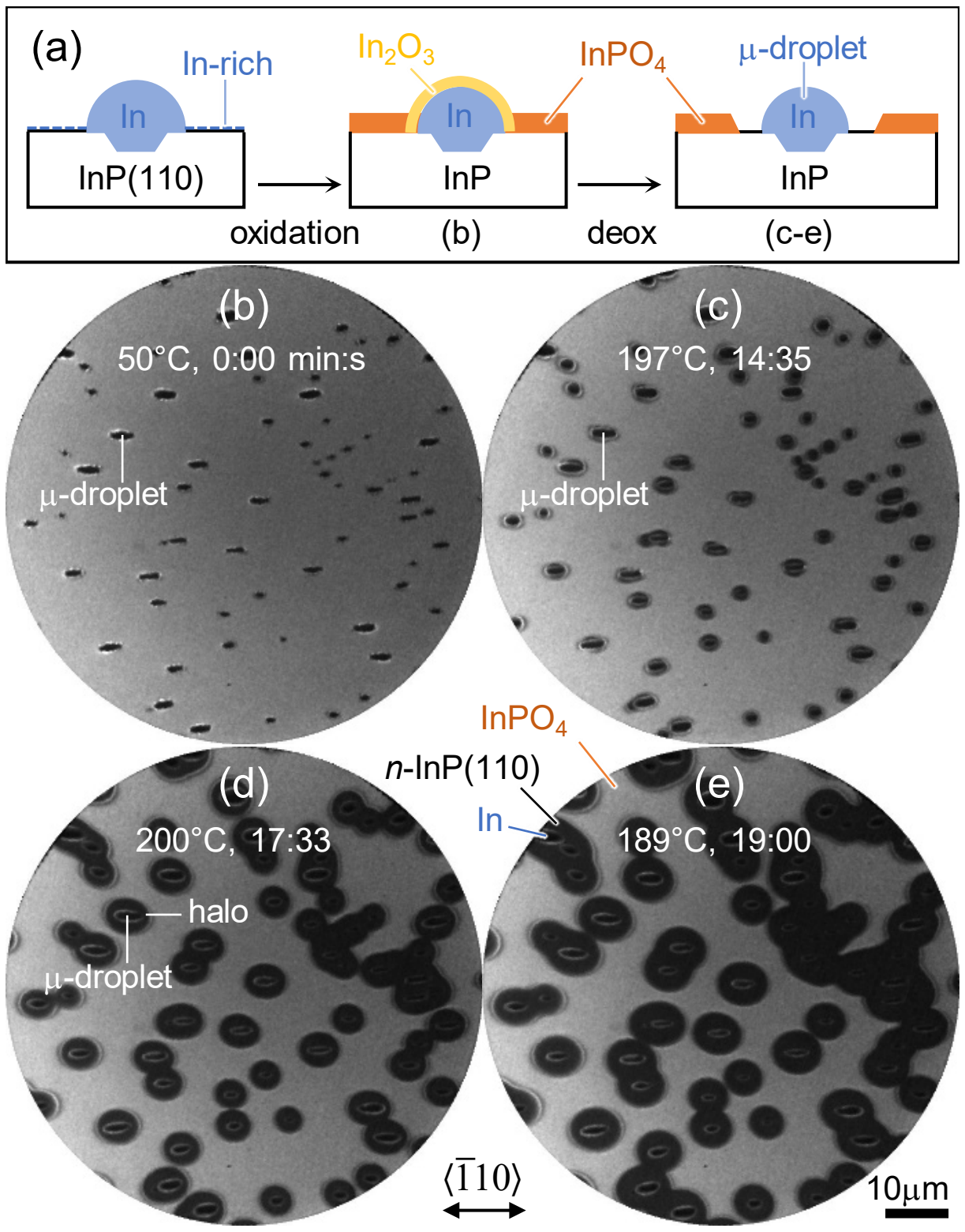

**Figure 8** Oxidation and (partial) deoxidation of sublimated InP(110): process and morphology. (a) Schematic cross-section showing the starting, sublimated surface undergoing thermal oxidation, followed by partial oxide desorption. LEEM image series showing the same area (b) at 50°C (initial oxidized surface), and when the temperature increases to (c) 197°C and (d) 200°C. Dark halos which emerge in (c) and grow in (d) are windows which look directly onto the InP surface. When sufficiently wide windows are open, the temperature is slightly reduced and maintained at 189°C as shown in (e). (b-e) Viewing field: 75 μm, $E = 0.13$ eV.

Post-oxidation, the surface morphology looks very much the same as pre-oxidation as seen in the LEEM image in Fig. 8(b). Under PEEM, however, droplets appear dim (see Fig. S5), indicating that the surface has been oxidized as dimming is due to the increased workfunction of the $In_2O_3$ surface (5.0 eV [36]) comparing to metallic In (4.12 eV [37]). These values lie close to the workfunction of clean InP(110) surface, 4.65 eV [38]. By slowly increasing $T$, the oxides on and around the curved μ-droplets surface will be preferentially desorbed over the flat, denuded areas as a result of metal-enhanced thermal desorption [39,40]. This is seen as dark halos/windows slowly opening in Figs. 8(c)-8(e). When sufficiently wide windows are opened, the heating can be reduced so that parts of the surface are still protected by the thermal oxides. This process is carried out and observed in situ, see video V5 (Supporting information). The chemical reactions behind the selective opening of oxide windows are centered around the μ-droplets which are large, thus only a thin layer of their surface has been oxidized. The bulk of the μ-droplets, far from the surface, remains essentially pure In. As $T$ increases, these In atoms react with the oxides on and around the μ-droplets to form volatile products which leave the surface. The reactions responsible for the desorption of oxides on the In droplets and the adjacent InP areas are, respectively,

$$In_2O_3 + In \rightarrow 3 \cdot InO \text{ (g) and}$$

$$2 \cdot InPO_4 + 6 \cdot In \rightarrow 8 \cdot InO \text{ (g)} + P_2 \text{ (g)}.$$

The desorption process is monitored by in situ LEEM and can be slowed/halted at will. Similar partial oxide openings have been observed on Si and GaAs [39,41]. The final frame in Fig. 8(e) shows the results where approximately half of the oxides have been desorbed and half of the InP(110) surface has been exposed.

The workfunction $\phi$ of the exposed InP(110) areas can now be assessed by varying the energy $E$ of the probing electrons and measuring image intensity following procedures detailed by Jobst [42]: By sweeping the probing electron energy $E$ from negative (mirror electron microscopy or MEM mode) to positive (LEEM mode), the intensity of the reflected beam decreases and reaches a workfunction $\phi$- or, equivalently, $E_F$-dependent minimum. At this point, the slow electrons are energetically in resonant with the surface and minimally reflected. Areas with different $\phi$ (or $E_F$) thus appear the darkest at different $E$ values. Based on this procedure, the relative workfunctions of the *n*- and *p*-InP(110) windows can be directly measured against those of thermal oxides.

For *n*-InP(110) sample with partial oxide windows, the energy-dependent intensities of selected areas on the oxides (blue curve) and the exposed InP surface (red) are shown in Fig. 9(a). The exposed *n*-InP regions reach the minimum intensity level at $E = 0.03$ eV whereas the oxides do so at $E = 0.48$ eV. The difference between the vacuum levels ($E_{vac}$) of the oxides and *n*-InP(110) is thus $\Delta E_{vac(ox-n)} = 0.48 - 0.03 = 0.45$ eV. The surface as observed at the two energy minima is shown in images (i) and (ii) in the inset. The two images are more or less negatives of each other since the relative intensity of the two regions reverses at $E$ ~0.36 eV.

For *p*-InP(110) sample with partial oxide windows, the results obtained following the same procedures are shown in Fig. 9(b). The exposed *p*-InP regions reach the minimum intensity level at $E = 0.41$ eV whereas the oxides do so at $E = 1.01$ eV. The surface as observed at the two energy minima is shown in images (iii) and (iv) in the inset. Since the system’s $E_F$ varies from day-to-day operation (corrections within ±1 eV are typical), exact $E_F$’s are not known and thus the minimum intensity energy $E$ of *p*-InP can not be directly compared to the *n*-InP case above. What can be meaningfully compared is the difference between the vacuum levels of the oxides and *p*-InP $\Delta E_{vac(ox-p)} = 1.01 - 0.41 = 0.60$ eV.

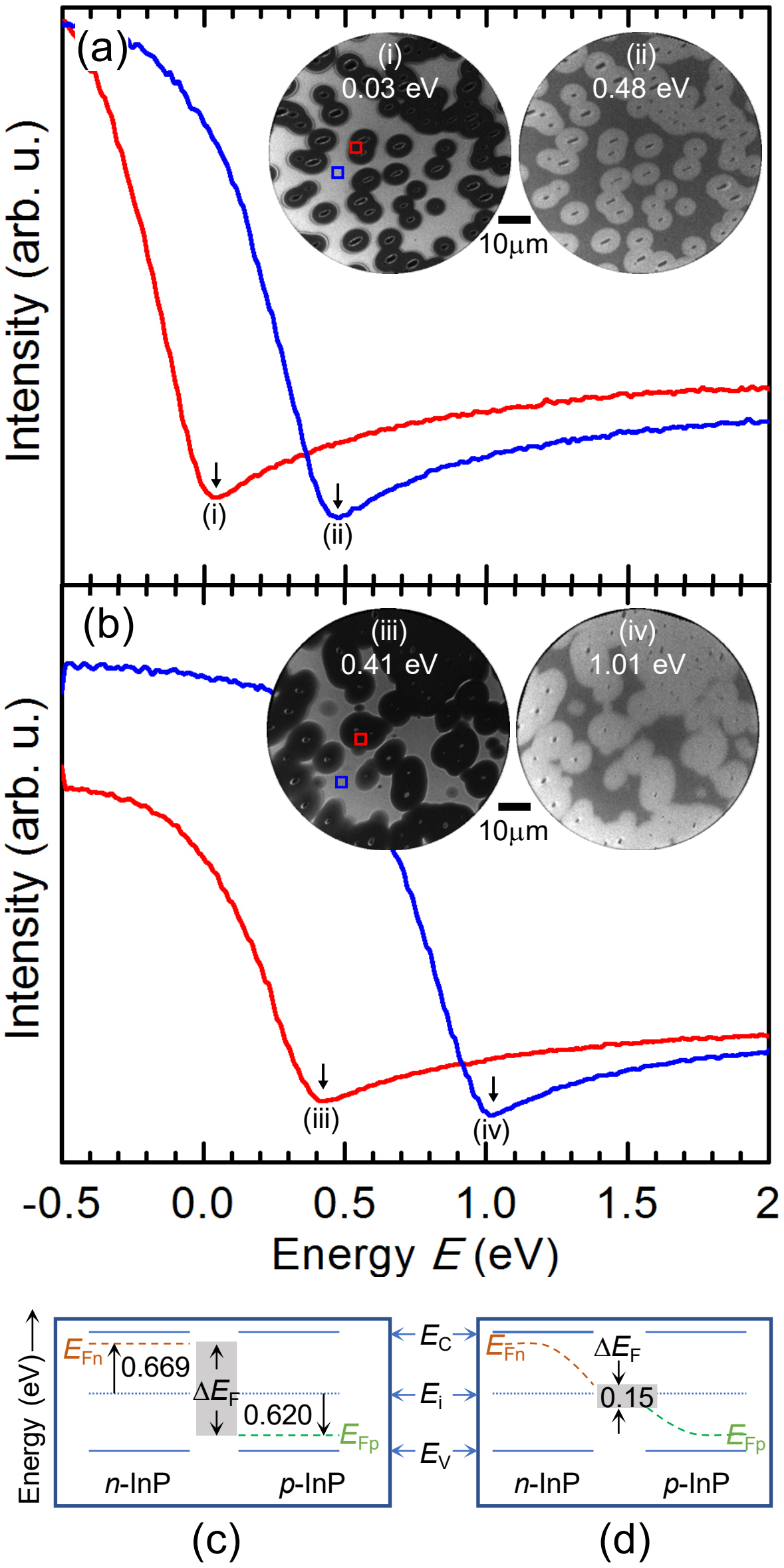

**Figure 9** Fermi level analyses of partially deoxidized surfaces of *n*- and *p*-InP(110). LEEM intensity-electron energy $E$ plots of representative areas on (a) *n*-InP(110) and (b) *p*-InP(110) where the oxides are intact (blue) or have been desorbed (red). For *n*-InP(110) in (a), LEEM images taken at $E$ = 0.03 eV (bright areas are oxides) and 0.48 eV (InP) are shown in insets (i) and (ii), respectively. For *p*-InP(110) in (b), LEEM images taken at $E$ = 0.41 eV (oxides) and 1.01 eV (InP) are shown in insets (iii) and (iv), respectively. Viewing fields of insets (i)-(iv): 75 μm. Samples temperature: ~60°C (no intentional heating, $I_F$ = 0 A). Schematic band diagrams in the insets in (a,b) show the band offsets between the oxides and InP as determined from the difference between the two energy minima in each case. Simplified band diagrams showing the Fermi levels $E_{Fn}$ for *n*-InP, $E_{Fp}$ for *p*-InP, and the difference $\Delta E_F$ for (c) as-received surfaces and (d) sublimated surfaces (sublimated sides are shown facing each other).

Assuming that $\phi$ of the identically grown oxides on *n*- and *p*-InP(110) are the same, the difference between $\phi$, hence $E_F$, of *n*- and *p*-InP(110) can be deduced from $\Delta\phi = \Delta E_F = 0.60 - 0.45 = 0.15$ eV, which is much lower than the nominal value of 1.29 eV determined using as-received dopant concentrations as shown in the schematic energy band diagram in Fig. 9(c). The reduced $\Delta E_F$ reflects the loss of dopant atoms to vacuum due to noncongruent sublimation, which results in $E_F$ bending toward the intrinsic level $E_i$ for both types of surfaces as shown schematically in Fig. 9(d) where $E_C$, $E_V$ and $E_i$ are drawn flat due to charge neutrality of III−V(110) surfaces [13]. The vacuum (sublimated) faces of *n*- and *p*-InP(110) are drawn facing each other in Fig. 9(d) to aid visual comparison. Thus, despite the high temperature processing that preceded the UV-induced negative growth stage, $\Delta E_F$ is still finite, which implies that the surfaces maintain the same conductivity type, though with much reduced dopant concentrations.

The difference in $E_F$ translates to different chemical potential gradient between metallic In droplets and InP(110) and it is the lower $E_{Fp}$ that causes greater material outflow from the micro droplets that results in nanodroplets on *p*- but not on *n*-InP(110) as shown above. Different $E_F$ can also cause different level of stress in the ultrathin In layers due to charge transfer and subsequent stabilization at the In/InP interface that involves the redistribution of the electrons to fit the Fermi wavelength [33]. This $E_F$-dependent stress is subtly different from QES: the former is due to charge transfer across the metal-semiconductor interface which affects quantum or electronic growth mechanism [32], whereas the latter is due to photoexcited electrons leaving the material into vacuum resulting in stress without lattice strain [23]. Charge transfer across metal-semiconductor

interfaces—for example, in $MoS_2$/Au [43]—is known to be accompanied by stress which could change various physical properties of the ultrathin layers.

# 4. Conclusions

Vacuum sublimated InP(110) yields ultrathin In layers that, during subsequent cooling and simultaneous UV exposure, breakup and grow into mounds when InP is *n*-type, or mounds and nanodroplets when InP is *p*-type. The different chemical potential landscape of the two types of surfaces is confirmed by the finite difference in Fermi level $\Delta E_{\mathrm{F}}$ which influences material transports on the surface. The results have several important implications. First, the fact that end morphology is demonstrably dependent upon surface conductivity type suggests possible use of electronic-controlled buffer layer or virtual substrate in metal-on-semiconductor deposition and epitaxy, particularly those involving low melting point metals such as Pb, Sn, Bi on electronic substrates such as Si, GaAs, InP. Second, the switchability between ultrathin 2D films and 3D droplets via UV offers a simple, attractive technique that is applicable to various SK- and VW-based systems, particularly those pertaining to the growth of self-assembled QDs, nanowires, and 2D van der Waals metal-semiconductor interfaces [44]. Negative growth, with or without UV, can also be integrated into planar processing toward the final stages of device fabrication, particularly at the metallization stage, with a clear benefit of superior metal-semiconductor contacts due to the lack of exposure to air. Finally, we speculate that substrate conductivity type and UV could be exploited together with conventional parameters (temperature, pressure, substrate crystallography, etc.) to grow technologically and fundamentally important metal-semiconductor heterostructures and interfaces.

# Supporting Information

Fig. S1, SEM image showing rectangular droplets of In on *n*-InP(110) (PDF); Fig. S2, XPS spectra of InP(110) surfaces at various stages of experiments (PDF); Fig. S3, AFM image and line scan of post-annealed *p*-InP(110) surface (PDF); Fig. S4, LEEM images of sublimated *n*-InP(110) after cooling (PDF); Fig. S5, The effects of oxidation on the metallicity of the In droplets on *n*-InP(110); Video V1, Time-lapse video of *n*-InP(110) during heating and cooling under UV (AVI); Video V2, Time-lapse video showing the effects of UV on the surface structure of sublimated *n*-InP(110) during cooling (AVI); Video V3, LEEM video showing the spreading of ultrathin In mounds on *n*-InP(110) during re-heating (AVI); Video V4, LEEM video showing the dissolution of nanodroplets on *p*-InP(110) (AVI); Video V5, LEEM video showing partial desorption of oxides on *n*-InP(110) (AVI).

# Acknowledgements

Generous access to Elmitec’s LEEM III system at Beamline 3.2Ub of the Synchrotron Light Research Institute (SLRI) is gratefully acknowledged. This work is funded by SLRI, National Research Council of Thailand (NRCT) and Chulalongkorn University (N42A650261).

# References

[1] J. Tersoff, D.E. Jesson, W.X. Tang, Running Droplets of Gallium from Evaporation of Gallium Arsenide, Science 324 (2009) 236-238.

[2] E. Hilner, A.A. Zakharov, K. Schulte, P. Kratzer, J.N. Andersen, E. Lundgren, A. Mikkelsen, Ordering of the Nanoscale Step Morphology As a Mechanism for Droplet Self-Propulsion, Nano Lett. 9 (2009) 2710-2714.

[3] S. Kanjanachuchai, C. Euaruksakul, Self-Running Ga Droplets on GaAs (111)A and (111)B Surfaces, ACS Appl. Mater. Interfaces 5 (2013) 7709-7713.

[4] S. Kanjanachuchai, C. Euaruksakul, Directions and Breakup of Self-Running In Droplets on Low-Index InP Surfaces, Cryst. Growth Des. 14 (2014) 830-834.

[5] M. Dąbrowski, Y. Dai, M. Hocevar, S. Frolov, H. Petek, Nanoscale guiding and shaping of indium droplets, Appl. Phys. Lett. 109 (2016) 261602.

[6] S. Kanjanachuchai, P. Photongkam, Planar Self-Assembly of Submicron and Nanoscale Wires and Grooves on III–V(110) Surfaces, Cryst. Growth Des. 17 (2017) 4413-4421.

[7] C. Zheng, W.-X. Tang, D.E. Jesson, Planar regions of GaAs (001) prepared by Ga droplet motion, J. Vac. Sci. Technol. A 34 (2016) 043201.

[8] S. Qin, J. Kim, Q. Niu, C.-K. Shih, Superconductivity at the Two-Dimensional Limit, Science 324 (2009) 1314-1317.

[9] M.G. Blaber, C.J. Engel, S.R.C. Vivekchand, S.M. Lubin, T.W. Odom, G.C. Schatz, Eutectic Liquid Alloys for Plasmonics: Theory and Experiment, Nano Lett. 12 (2012) 5275-5280.

[10] Z.M. Wang, B.L. Liang, K.A. Sablon, G.J. Salamo, Nanoholes fabricated by self-assembled gallium nanodrill on GaAs(100), Appl. Phys. Lett. 90 (2007) 113120.

[11] J. Wu, Z.M. Wang, Droplet epitaxy for advanced optoelectronic materials and devices, J. Phys. D: Appl. Phys. 47 (2014) 173001.

[12] S. Kanjanachuchai, T. Wongpinij, C. Euaruksakul, P. Photongkam, In situ observation and control of ultrathin In layers on sublimated InP(100) surfaces, Appl. Surf. Sci. 542 (2021) 148549.

[13] J. Venables, Introduction to Surface and Thin Film Processes, Cambridge University Press, 2000.

[14] M.E. Schrader, Young-Dupre Revisited, Langmuir 11 (1995) 3585-3589.

[15] M. Zander, J. Nishinaga, K. Iga, Y. Horikoshi, Area selective epitaxy of InAs on GaAs(001) and GaAs(111)A by migration enhanced epitaxy, J. Cryst. Growth 323 (2011) 9-12.

[16] B.L. Liang, Z. Wang, K.A. Sablon, Y. Mazur, G.J. Salamo, Influence of GaAs Substrate Orientation on InAs Quantum Dots: Surface Morphology, Critical Thickness, and Optical Properties, Nanoscale Res. Lett. 2 (2007) 609-613.

[17] S. Adachi, Properties of semiconductor alloys: group-IV, III-V and II-VI semiconductors, John Wiley & Sons, 2009.

[18] B.K. Tanner, P.J. Parbrook, C.R. Whitehouse, A.M. Keir, A.D. Johnson, J. Jones, D. Wallis, L.M. Smith, B. Lunn, J.H.C. Hogg, Dependence of the critical thickness on Si doping of InGaAs on GaAs, Appl. Phys. Lett., 77 (2000) 2156-2158.

[19] B.A. Joyce, D.D. Vvedensky, Self-organized growth on GaAs surfaces, Mater. Sci. Eng. R 46 (2004) 127-176.

[20] C. Euaruksakul, N. Jearanaikoon, W. Bussayaporn, N. Kamonsutthipaijit, P. Photongkam, S. Tunmee, P. Songsiriritthigul, Photoemission electron microscopy beamline at the Synchrotron Light Research Institute, J. Phys. Conf. Ser. 425 (2013) 182011.

[21] K. Shorlin, M. Zinke-Allmang, Shape cycle of Ga clusters on GaAs during coalescence growth, Surf. Sci. 601 (2007) 2438-2444.

[22] F. Riesz, L. Dobos, J. Karányi, Thermal decomposition of bulk and heteroepitaxial (100) InP surfaces: A combined in situ scanning electron microscopy and mass spectrometric study, J. Vac. Sci. Technol. B 16 (1998) 2672-2674.

[23] H. Hu, M. Liu, Z.F. Wang, J. Zhu, D. Wu, H. Ding, Z. Liu, F. Liu, Quantum Electronic Stress: Density-Functional-Theory Formulation and Physical Manifestation, Phys. Rev. Lett. 109 (2012) 055501.

[24] Y. Li, S. He, Z. Xu, Z. Luo, H. Xiao, Y. Tian, L. Jiang, Investigation on the intrinsic wetting thresholds of liquids by measuring the interaction forces of self-assembled monolayers, Nano Res. 15 (2022) 4344.

[25] S.-W. Kim, H.-J. Kim, F. Ming, Y. Jia, C. Zeng, J.-H. Cho, Z. Zhang, Equivalence of electronic and mechanical stresses in structural phase stabilization: A case study of indium wires on Si(111), Phys. Rev. B 91 (2015) 174434.

[26] M.C. Tringides (Ed.), Surface Diffusion: Atomistic and Collective Processes, NATO ASI Series, Springer, 1997.

[27] M.S. Altman, W.F. Chung, C.H. Liu, LEEM Phase Contrast, Surf. Rev. Lett. 5 (1998) 1129-1141.

[28] B. Poelsema, A. Safaei, R. van Gastel, H.J.W. Zandvliet, A. van Houselt, Quantum size stabilization of $Ge_3Pt$ nanofilms on Ge(001), Phys. Rev. Mater. 3 (2019) 065005.

[29] J.A. Venables, G.D.T. Spiller, M. Hanbucken, Nucleation and growth of thin films, Rep. Prog. Phys. 47 (1984) 399-459.

[30] A.R. Smith, K.-J. Chao, Q. Niu, C.-K. Shih, Formation of Atomically Flat Silver Films on GaAs with a "Silver Mean" Quasi Periodicity, Science 273 (1996) 226-228.

[31] S.M. Kennedy, C.X. Zheng, W.X. Tang, D.M. Paganin, D.E. Jesson, Caustic imaging of gallium droplets using mirror electron microscopy, Ultramicroscopy 111 (2011) 356-363.

[32] Z. Zhang, Q. Niu, C.-K. Shih, “Electronic Growth” of Metallic Overlayers on Semiconductor Substrates, Phys. Rev. Lett. 80 (1998) 5381.

[33] T.R.J. Bollmann, R. van Gastel, H.J.W. Zandvliet, B. Poelsema, Quantum Size Effect Driven Structure Modifications of Bi Films on Ni(111), Phys. Rev. Lett. 107 (2011) 176102.

[34] S. Kiravittaya, H. Heidemeyer, O.G. Schmidt, Growth of three-dimensional quantum dot crystals on patterned GaAs (001) substrates, Physica E 23 (2004) 253-259.

[35] S.M. Sze, Semiconductor Devices: Physics and Technology, 2nd ed., Wiley, 2002.

[36] C.A. Pan and T.P. Ma, Work function of $In_2O_3$ film as determined from internal photoemission, Appl. Phys. Lett. 37 (1980) 714-716.

[37] H.B. Michaelson, The work function of the elements and its periodicity, J. Appl. Phys. 48 (1977) 4729-4733.

[38] T.E. Fischer, Photoelectric Emission and Work Function of InP, Phys. Rev. 142 (1966) 519-523.

[39] S. Kanjanachuchai, T. Wongpinij, C. Euaruksakul, P. Photongkam, Au-catalyzed desorption of GaAs oxides, Nanotechnology 30 (2019) 215703.

[40] J.H. Lee, Z.M. Wang, G.J. Salamo, Ga-triggered oxide desorption from GaAs(100) and non-(100) substrates, Appl. Phys. Lett., 88 (2006) 252108-252103.

[41] F. Leroy, T. Passanante, F. Cheynis, S. Curiotto, E.B. Bussmann, P. Müller, Catalytically enhanced thermal decomposition of chemically grown silicon oxide layers on Si(001), Appl. Phys. Lett. 108 (2016) 111601.

[42] J. Jobst, L.M. Boers, C. Yin, J. Aarts, R.M. Tromp, S.J. van der Molen, Quantifying work function differences using low-energy electron microscopy: The case of mixed-terminated strontium titanate, Ultramicroscopy 200 (2019) 43-49.

[43] S.E. Panasci, E. Schilirò, F. Migliore, M. Cannas, F.M. Gelardi, F. Roccaforte, F. Giannazzo, S. Agnello, Substrate impact on the thickness dependence of vibrational and optical properties of large area $MoS_2$ produced by gold-assisted exfoliation, Appl. Phys. Lett. 119 (2021) 093103.

[44] J. Lyu, J. Pei, Y. Guo, J. Gong, H. Li, A New Opportunity for 2D van der Waals Heterostructures: Making Steep-Slope Transistors, Adv. Mater. 32 (2020) 1906000.

(For Table of Contents Use Only)

**Table of Contents Graphic**

# UV-induced negative growth of In nanodroplets and mounds from ultrathin In layers on sublimated InP(110)

Songphol Kanjanachuchai, Thipusa Wongpinij, Pat Photongkam, Chanan Euaruksakul

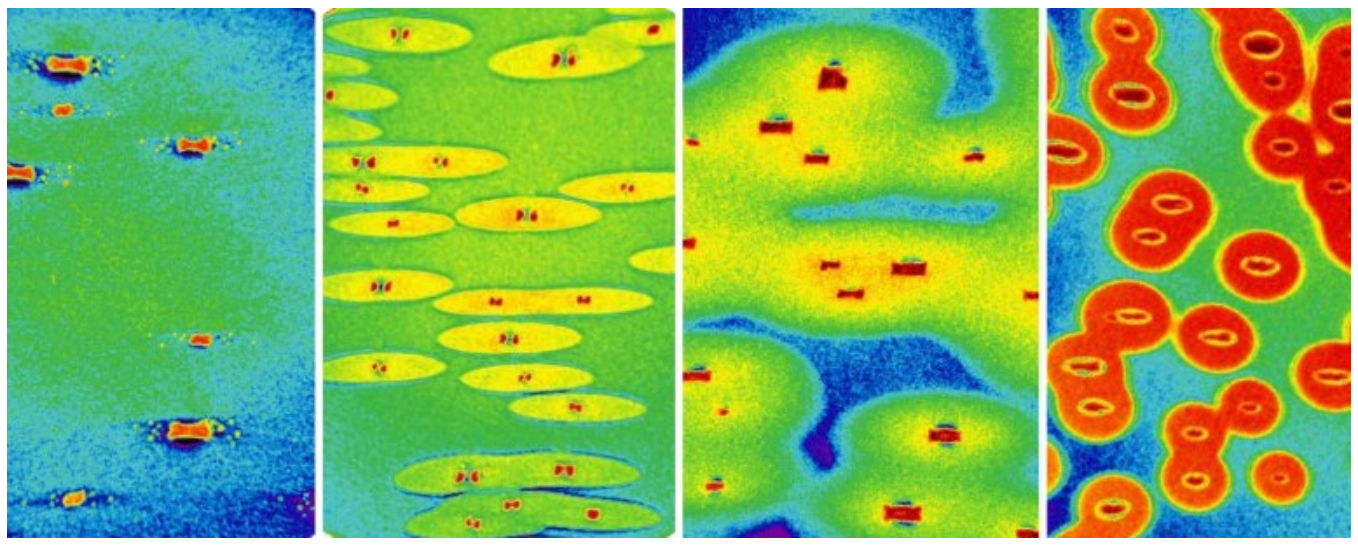

## Synopsis

Negative growth of ultrathin In layers, mounds and nanodroplets on previously sublimated but cooling InP(110) surfaces under ultraviolet light is captured in situ in these photoemission- and/or low-energy electron microscopy images (pseudo-colored).